\documentclass[final,5p,times,twocolumn]{elsarticle}

\usepackage{amsmath,amssymb,graphicx,booktabs,empheq}

\newcommand{\bs}{\boldsymbol{\sigma}}
\newcommand{\avg}[1]{\langle #1\rangle}
\newcommand{\ket}[1]{\lvert #1\rangle}

\journal{Physics Letters A}

\begin{document}

\begin{frontmatter}

\title{Bloch-length criterion for solutions of the quantum Rabi model as a fourth-order nonlinear differential equation}

\author[iau]{Ghasem Asadi Cordshooli\corref{cor1}}
\ead{ghascor@iau.ac.ir}
\author[arak]{Mehdi Mirzaee}
\cortext[cor1]{Corresponding author.}
\address[iau]{Department of Physics, YI.C., Islamic Azad University, Tehran, Iran}
\address[arak]{Department of Physics, Faculty of Science, Arak University, Arak, 38156-8-8349, Iran}

\begin{abstract}
In our previous work, the quantum Rabi model in the Heisenberg picture was reduced under the mean-field approximation to a fourth-order nonlinear differential equation for the position expectation value. Here, its three initial-condition-dependent constants combine into a single parameter proportional to the conserved energy. The Bloch vector is reconstructed from the position expectation value and its first three time derivatives. An exact identity separates the initial squared Bloch-length error from subsequent changes due to the equation residual. At weak coupling, assigning the entire initial amplitude to the atomic-frequency branch violates the Bloch-length bound. On the oscillator branch, the leading position error arises from omission of the atomic oscillation. When the uncoupled oscillations attain opposite extrema simultaneously within the considered interval, replacing the final harmonic balance condition with the initial acceleration condition leaves the maximum position error unchanged to leading order.

\end{abstract}


\end{frontmatter}

\section{Introduction}
\label{sec:intro}

The quantum Rabi model \cite{Rabi1937} describes the interaction of a two-level system with a single bosonic mode. Unlike the Jaynes--Cummings model (JCM) \cite{JC1963}, it retains the counter-rotating terms, which become particularly important in the ultrastrong and deep-strong coupling regimes \cite{FornDiaz2019,Kockum2019}. The model is integrable in the sense of Braak \cite{Braak2011}, and its exact dynamics has been investigated \cite{Wolf2012,Xie2017}. It has been realized in trapped ions \cite{Leibfried2003} and circuit QED \cite{FornDiaz2019}, with applications ranging from quantum batteries \cite{QB} to quantum heat engines \cite{QHE}.

In the Heisenberg picture, the quantum Rabi model is described by a system of five first-order operator differential equations. When the mean-field approximation is applicable, a closed system of ordinary differential equations for the expectation values is obtained. In our previous work \cite{ACM2020}, this system was reduced to a single fourth-order nonlinear differential equation for the position expectation value, and approximate solutions were obtained using the harmonic balance method (HBM) \cite{Mickens2010,Krack2019}. It was also shown that the rotating-wave approximation modifies the conventional relation between velocity and canonical momentum \cite{Ford1996}.

Although the conservation of energy and spin length in the corresponding semiclassical spin--oscillator system is well established \cite{BZT1976,MS2018}, and special periodic solutions are known \cite{Kujawski1988,Jelenska1990}, the connection between these conserved quantities and the fourth-order equation deserves further investigation. In particular, the elimination of the spin variables raises a question: how can the physical constraints on the atomic state be imposed directly on the solutions of the reduced equation?

Physical admissibility alone does not establish the accuracy of an approximate solution. In harmonic balance, a small equation residual does not necessarily imply that all prescribed initial conditions are satisfied. A posteriori error analysis of ordinary differential equations distinguishes the effects of initial-data errors from those of residuals accumulated during evolution \cite{Estep1995}. The residual identity derived here separates these effects for the reconstructed squared Bloch-vector length.

In the present work, the three constants of the fourth-order equation are identified through their connection to the conserved energy. This identification enables the reconstruction of the Bloch vector directly from the position expectation value and its time derivatives. The resulting expression for the Bloch-vector length is then used to assess the approximate solutions obtained by HBM. Particular attention is given to the weak-coupling regime, where the atomic and field frequencies contribute differently to the dynamics. The accuracy of the weak-coupling estimate is subsequently examined at stronger coupling.

The paper is organized as follows. Section~\ref{sec:model} establishes the connection between the constants of the fourth-order equation and the conserved energy. Section~\ref{sec:bloch} presents the reconstruction of the Bloch vector, the physical admissibility criterion and the limitations of the reconstruction for anisotropic couplings. Sections~\ref{sec:weak} and \ref{sec:strong} examine the approximate solutions in the weak- and stronger-coupling regimes, respectively.

\section{Reduction of the equation coefficients to a single energy parameter}
\label{sec:model}

We adopt the position--momentum representation of the quantum Rabi Hamiltonian used in our previous work \cite{ACM2020} [Eq.~(2)]:
\begin{equation}
\hat H=\frac{\hbar\omega}{2}\hat\sigma_z+\frac{\hat p^2}{2m}
+\frac{m\nu^2}{2}\hat x^2+\hbar k\hat x\hat\sigma_x,
\label{eq:H}
\end{equation}
where $\omega$ and $\nu$ are the atomic transition and oscillator frequencies, respectively, and $k=\lambda\sqrt{2m\nu/\hbar}$, with $\lambda$ the coupling frequency and $m$ the mass parameter of the oscillator. Applying the mean-field approximation to the Heisenberg equations (4)--(8) of Ref.~\cite{ACM2020} gives
\begin{subequations}\label{eq:heis}
\begin{empheq}[left=\empheqlbrace]{align}
\dot\sigma_x&=-\omega\sigma_y,\label{eq:heis-a}\\
\dot\sigma_y&=\omega\sigma_x-2kx\sigma_z,\label{eq:heis-b}\\
\dot\sigma_z&=2kx\sigma_y,\label{eq:heis-c}\\
\dot x&=p/m,\label{eq:heis-d}\\
\dot p&=-m\nu^2x-\hbar k\sigma_x,\label{eq:heis-e}
\end{empheq}
\end{subequations}
where $x=\avg{\hat x}$, $p=\avg{\hat p}$ and $\sigma_i=\avg{\hat\sigma_i}$. Eliminating all time-dependent variables except $x$ yields
\begin{multline}
x^{(4)}+(\nu^2+\omega^2+4k^2x^2)\ddot x\\
+\bigl(\nu^2\omega^2+4\lambda^2\nu\omega\sigma_z(0)
+4k^2C_1\\
+4k^2\nu^2 C_2-2k^2\dot x^2\bigr)x
+2k^2\nu^2x^3=0,
\label{eq:main}
\end{multline}
where $x^{(4)}$ is the fourth time derivative and
\begin{equation}
C_1=-x(0)\ddot x(0)+\tfrac12\dot x^2(0),\qquad
C_2=-\tfrac12x^2(0).
\label{eq:C1C2}
\end{equation}
For $\sigma_z(0)=-1$, this recovers Eq.~(19) of our previous work, where the constants and the validity of the factorization $\avg{\hat x\hat\sigma_i}\simeq x\sigma_i$ for a well-localized position variable were discussed.

In the coefficient of $x$ in Eq.~\eqref{eq:main}, the three constants $\sigma_z(0)$, $C_1$ and $C_2$ occur only in the combination
\begin{equation}
\mathcal K=4\lambda^2\nu\omega\sigma_z(0)+4k^2(C_1+\nu^2 C_2).
\label{eq:Kdef}
\end{equation}
Within the mean-field approximation adopted in Ref.~\cite{ACM2020}, the expectation value of Hamiltonian~\eqref{eq:H} is approximated by
\begin{equation}
E=\frac{\hbar\omega}{2}\sigma_z+\frac{p^2}{2m}
+\frac{m\nu^2}{2}x^2+\hbar kx\sigma_x.
\label{eq:E}
\end{equation}
It is conserved by Eqs.~\eqref{eq:heis-a}--\eqref{eq:heis-e}, as direct differentiation shows. Here $E$ is the energy of the closed equations, not the exact quantum expectation $\avg{\hat H}$, which also includes fluctuations and correlations.

Equation~\eqref{eq:heis-d} gives $p=m\dot x$. Substituting its time derivative into Eq.~\eqref{eq:heis-e} yields $\hbar k\sigma_x=-m(\ddot x+\nu^2x)$. Substituting these relations into Eq.~\eqref{eq:E} at $t=0$ and using Eq.~\eqref{eq:C1C2} gives $E=\hbar\omega\sigma_z(0)/2+m(C_1+\nu^2 C_2)$. Comparing this with Eq.~\eqref{eq:Kdef}, using $\hbar k^2/m=2\lambda^2\nu$, immediately yields
\begin{equation}
\mathcal K=\frac{4k^2}{m}E.
\label{eq:KE}
\end{equation}
The three constants in the fourth-order equation can therefore be replaced by the conserved energy. To make this explicit and separate the linear differential operator, Eq.~\eqref{eq:main} is rewritten as
\begin{multline}
\Bigl(\frac{d^2}{dt^2}+\nu^2\Bigr)
\Bigl(\frac{d^2}{dt^2}+\omega^2\Bigr)x\\
+4k^2\Bigl(x^2\ddot x-\tfrac12 x\dot x^2
+\tfrac{\nu^2}{2}x^3+\frac{E}{m}x\Bigr)=0 .
\label{eq:compact}
\end{multline}
The physical parameters remain fixed; only one initial-condition-dependent parameter, $E$, enters the equation.

We choose the initial state $\ket{g,\alpha}$, where the atom is in its ground state and the oscillator is in a coherent state with real $\alpha$. The corresponding initial conditions are
\begin{equation}
\begin{aligned}
x(0)&=A,\quad p(0)=0,\\
\sigma_x(0)&=\sigma_y(0)=0,\quad \sigma_z(0)=-1,
\end{aligned}
\label{eq:init}
\end{equation}
where $A\equiv x(0)=\langle\alpha|\hat x|\alpha\rangle=\alpha\sqrt{2\hbar/(m\nu)}$. The energy corresponding to these initial conditions is
\begin{equation}
E_g=\tfrac12m\nu^2 A^2-\tfrac12\hbar\omega.
\label{eq:Eg}
\end{equation}
This fixes the energy parameter for the initial state considered.

\section{Bloch vector reconstruction and admissibility}
\label{sec:bloch}

Using $p=m\dot x$ in Eq.~\eqref{eq:heis-e} gives $\sigma_x$. Differentiating this expression and using Eq.~\eqref{eq:heis-a} gives $\sigma_y$:
\begin{equation}
\begin{aligned}
\sigma_x&=-\frac{m}{\hbar k}(\ddot x+\nu^2x),\\
\sigma_y&=\frac{m}{\hbar k\omega}(\dddot x+\nu^2\dot x).
\end{aligned}
\label{eq:sxsy}
\end{equation}
The remaining component is the atomic population inversion. Solving Eq.~\eqref{eq:E} for $\sigma_z$ and substituting $p$ and $\sigma_x$ gives
\begin{equation}
\sigma_z=\frac{2}{\hbar\omega}
\Bigl(E-\frac{m}{2}\dot x^2+\frac{m\nu^2}{2}x^2+mx\ddot x\Bigr).
\label{eq:sz}
\end{equation}
Thus all three components of the Bloch vector are expressed in terms of $E$, $x$ and its first three derivatives for $k\omega\ne0$, even when $x=0$.

Conversely, substituting these reconstructed components and $p=m\dot x$ into Eqs.~\eqref{eq:heis-a}--\eqref{eq:heis-e} satisfies four equations identically. The remaining equation, Eq.~\eqref{eq:heis-b}, reduces to Eq.~\eqref{eq:compact}. Thus the scalar equation and the original system are equivalent at fixed energy for $k\omega\ne0$.

For a two-level atom the Bloch-vector length is $S=\sqrt{\sigma_x^2+\sigma_y^2+\sigma_z^2}$ and physical density operators require $0\leq S\leq1$. Substituting Eqs.~\eqref{eq:heis-a}--\eqref{eq:heis-c} into $dS^2/dt=2(\sigma_x\dot\sigma_x+\sigma_y\dot\sigma_y+\sigma_z\dot\sigma_z)$ gives $dS^2/dt=0$. For the pure initial atomic state specified by the initial conditions in Eq.~\eqref{eq:init}, we therefore require $S(t)=1$ within the closed equations. This is not a general purity requirement for the reduced atomic state of the exact quantum system, which can become entangled with the oscillator.

The scalar equation at fixed energy does not select the value of $S$. A solution with $S>1$ is unphysical, whereas one with $S<1$ cannot describe the chosen pure initial atomic state under Eq.~\eqref{eq:heis}. The Bloch-vector length thus supplies a separate admissibility criterion.

A simpler necessary condition, involving only the first two Bloch components, follows from $\sigma_x^2+\sigma_y^2\leq S^2$. Substituting Eq.~\eqref{eq:sxsy} gives
\begin{equation}
(\ddot x+\nu^2x)^2+
\frac{(\dddot x+\nu^2\dot x)^2}{\omega^2}
\leq\Bigl(\frac{\hbar k}{m}\Bigr)^2 S^2.
\label{eq:ellipse}
\end{equation}
Equality occurs at $\sigma_z=0$. The projected length $S_\perp=\sqrt{\sigma_x^2+\sigma_y^2}$ therefore reaches unity at equatorial crossings for a pure atomic state. The projected Bloch trajectory is also a rescaled phase portrait of $u=\ddot x+\nu^2x$ and its derivative: $(\sigma_x,\sigma_y)=\frac{m}{\hbar k}(-u,\dot u/\omega)$.

Equations~\eqref{eq:heis-a}, \eqref{eq:heis-d} and \eqref{eq:heis-e} also hold for exact quantum expectation values, since their operator counterparts are linear and require no factorization. Hence Eq.~\eqref{eq:sxsy} is valid without the mean-field approximation. Since $|\avg{\hat{\bs}}|\leq1$, the bound~\eqref{eq:ellipse} with $S=1$ on its right-hand side applies also to the exact quantum position expectation value \cite{Braak2011,Wolf2012}.

\begin{figure}[t]
\centering
\includegraphics[width=\columnwidth]{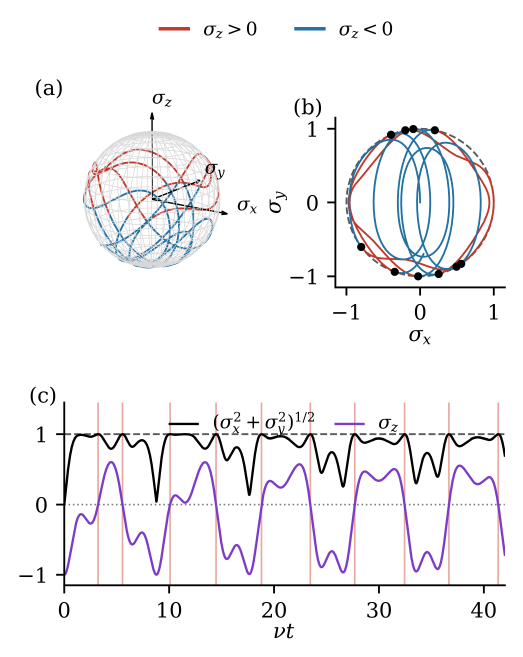}
\caption{Bloch trajectory from the initial state~\eqref{eq:init}, with $\hbar=m=\nu=1$, $\omega=0.7$, $k=0.35$ and $\alpha=1.5$. (a) Motion on the unit Bloch sphere. (b) Projection onto the $\sigma_x$--$\sigma_y$ plane, with equatorial crossings marked by black dots on the dashed unit circle. (c) The projected length $S_\perp$ (black) and population inversion $\sigma_z$ (purple); vertical lines mark the equatorial crossings. In (a) and (b), red and blue indicate positive and negative inversion, respectively.}
\label{fig:shadow}
\end{figure}

Figure~\ref{fig:shadow} illustrates this bound on a trajectory obtained by integrating Eq.~\eqref{eq:heis}. At each of the ten equatorial crossings in $0\leq\nu t\leq42$, the projected length is unity (to within $10^{-13}$ in the numerical calculation).

Using the reconstruction relations~\eqref{eq:sxsy} and \eqref{eq:sz}, without assuming that $x(t)$ fully satisfies Eq.~\eqref{eq:compact}, we obtain the time derivative of the squared Bloch-vector length as
\[
\frac{dS^2}{dt}=2\sigma_y(\dot\sigma_y-\omega\sigma_x+2kx\sigma_z).
\]
The expression in parentheses is the left-hand side of Eq.~\eqref{eq:heis-b} after all terms have been moved to one side. It vanishes for an exact solution but does not necessarily vanish for an approximate solution and thus represents the residual of Eq.~\eqref{eq:heis-b}. Expressing the Bloch-vector components in terms of $x(t)$ and its time derivatives using Eqs.~\eqref{eq:sxsy} and \eqref{eq:sz}, we obtain this residual in terms of the residual $R_E[x]$ of the fourth-order differential equation~\eqref{eq:compact}, defined as its left-hand side:
\begin{equation}
\dot\sigma_y-\omega\sigma_x+2kx\sigma_z
=\frac{m}{\hbar k\omega}R_E[x].
\label{eq:defect}
\end{equation}
Consequently,
\begin{equation}
\boxed{\frac{dS^2}{dt}=\frac{2m}{\hbar k\omega}\sigma_y R_E[x].}
\label{eq:identity}
\end{equation}
Equation~\eqref{eq:identity} establishes an exact relation between the rate of change of the squared Bloch-vector length and the residual of the fourth-order differential equation. This relation is independent of the method used to obtain the approximate solution.

Within the validity of the mean-field approximation, the Bloch-vector length of the exact solution remains unity at all times for an initially pure atomic state. Integrating Eq.~\eqref{eq:identity} for the prescribed energy $E_g$, we obtain
\begin{multline}
S^2(t)-1=S^2(0)-1\\
+\frac{2m}{\hbar k\omega}\int_0^t
\sigma_y(\tau)R_{E_g}[x](\tau)\,d\tau .
\label{eq:integral}
\end{multline}
Equation~\eqref{eq:integral} identifies two contributions to the deviation of the squared Bloch-vector length from unity: the initial deviation and its subsequent variation due to the equation residual. Reducing the residual does not necessarily reduce the initial deviation. Moreover, because of the factor $\sigma_y$ in the integrand, a small variation in the Bloch-vector length does not necessarily imply a small equation residual.

To examine the limitations of the Bloch-length criterion, we consider two examples.

In the first example, we impose three initial conditions, $x(0)=A$, $\dot x(0)=0$ and $\dddot x(0)=0$, but leave the initial acceleration unspecified. For the energy $E_g$, Eqs.~\eqref{eq:sxsy} and \eqref{eq:sz} yield $\sigma_y(0)=0$ and $\sigma_z(0)=-1-\beta s$, where $s=\sigma_x(0)$ and $\beta=2kA/\omega$. The squared initial Bloch-vector length then satisfies
\begin{equation}
S^2(0)-1=2\beta s+(1+\beta^2)s^2.
\label{eq:initial}
\end{equation}
Imposing $S(0)=1$ in Eq.~\eqref{eq:initial} gives two distinct roots for $\beta\ne0$: $s_1=0$ and $s_2=-2\beta/(1+\beta^2)$. Both roots correspond to pure atomic states, but only the first corresponds to the prescribed initial atomic ground state, $(0,0,-1)$. According to Eq.~\eqref{eq:sxsy}, this root is selected by imposing the initial acceleration condition $\ddot x(0)=-\nu^2 A$. Thus, unit initial Bloch-vector length does not necessarily imply that all prescribed initial conditions are satisfied.

In the second example, we consider the function $x(t)=A\cos\nu t$, which satisfies all four prescribed initial conditions. Substituting this function into Eqs.~\eqref{eq:sxsy} and \eqref{eq:sz} for the energy $E_g$, we obtain $\sigma_x(t)=\sigma_y(t)=0$ and $\sigma_z(t)=-1$. The Bloch-vector length therefore remains unity at all times. However, substituting the same function into Eq.~\eqref{eq:compact} yields the residual
\[
R_{E_g}[x](t)=-4\lambda^2\nu\omega A\cos\nu t.
\]
For nonzero amplitude and coupling, this residual does not vanish identically. The reason why the Bloch-vector length remains constant despite the nonzero residual follows directly from Eq.~\eqref{eq:identity}: the component $\sigma_y$, which multiplies the residual, vanishes identically.

These two examples demonstrate that unit Bloch-vector length is a necessary condition for the solution corresponding to the prescribed pure initial atomic state, but it guarantees neither satisfaction of the initial conditions nor satisfaction of the differential equation.

The reconstruction above relies on the velocity--momentum relation~\eqref{eq:heis-d}. To delimit its applicability, consider the full anisotropic Rabi Hamiltonian \cite{Aniso2014},
\begin{multline*}
\hat H=\hat H_0+\hbar g_1(\hat a\hat\sigma_+
+\hat a^\dagger\hat\sigma_-)\\
+\hbar g_2(\hat a\hat\sigma_-+\hat a^\dagger\hat\sigma_+),
\end{multline*}
where $\hat H_0$ comprises the first three terms of Hamiltonian~\eqref{eq:H}, $g_1$ and $g_2$ are the rotating and counter-rotating coupling strengths, respectively, and $\hat\sigma_\pm=(\hat\sigma_x\pm i\hat\sigma_y)/2$. With $\ell=\sqrt{\hbar/(2m\nu)}$ and $\hat a=(\hat x+i\hat p/m\nu)/(2\ell)$, the full Hamiltonian becomes
\begin{multline*}
\hat H=\hat H_0+\frac{\hbar(g_1+g_2)}{2\ell}\hat x\hat\sigma_x\\
+(g_2-g_1)\ell\hat p\hat\sigma_y.
\end{multline*}
Using $[\hat x,\hat p^2]=2i\hbar\hat p$ and $[\hat x,\hat p\hat\sigma_y]=i\hbar\hat\sigma_y$ in the Heisenberg equation for $\hat x$ gives
\begin{equation*}
\frac{d\hat x}{dt}=\frac{[\hat x,\hat H]}{i\hbar}
=\frac{\hat p}{m}+(g_2-g_1)\ell\hat\sigma_y.
\end{equation*}
Taking the expectation value yields $\dot x=p/m+(g_2-g_1)\ell\sigma_y$. No factorization is required, since the operator equation contains no products of dynamical operators. Equation~\eqref{eq:heis-d} is recovered for $g_1=g_2=\lambda$, whereas $g_2=0$ gives the Jaynes--Cummings velocity--momentum relation \cite{ACM2020,Ford1996}. The atomic equations of the anisotropic model also involve momentum-dependent correlations. In view of $\Delta x\,\Delta p\geq\hbar/2$, the strong position localization invoked in Ref.~\cite{ACM2020} does not by itself justify neglecting these correlations. Accordingly, the reconstruction~\eqref{eq:sxsy}--\eqref{eq:sz} and the justification of the mean-field approximation cannot be carried over unchanged to the anisotropic model.

\section{Assessment of harmonic balance solutions}
\label{sec:weak}

\subsection{Physical admissibility of the HBM solutions}
\label{sub:roots}

The first-order harmonic balance solution obtained in Ref.~\cite{ACM2020} is $x_1(t)=A\cos\Omega_1t$, where $\Omega_1$ is determined by Eq.~(23) of that reference:
\begin{equation}
\Omega_1^4+M_1\Omega_1^2+N_1=0,
\label{eq:char}
\end{equation}
with $M_1=k^2A^2/2-\nu^2-\omega^2$ and $N_1=\nu^2\omega^2-4\lambda^2\nu\omega-k^2A^2\nu^2/2$. For the parameters of Ref.~\cite{ACM2020} ($\nu=1$, $\omega=0.7$, $\lambda=7.7136\times10^{-6}$, $k=2.7367\times10^{-3}$, $\alpha=1$ and $A=5.637154\times10^{-3}$), Eq.~\eqref{eq:char} has two positive frequency roots, one close to $\nu$ and the other close to $\omega$.

Substitution of the HBM solution into Eq.~\eqref{eq:sxsy} gives
\begin{equation}
\sigma_x(t)=\frac{mA}{\hbar k}(\Omega_1^2-\nu^2)\cos\Omega_1t.
\label{eq:sxmax}
\end{equation}
The amplitude of this oscillation must not exceed unity. The corresponding amplitudes for the two roots are $4.2\times10^{-5}$ and $6.6\times10^4$, respectively. The second response is therefore excluded by the physical requirement $|\sigma_x|\leq1$.

For both responses the residual is small: the maximum magnitude of the left-hand side of Eq.~\eqref{eq:main} over one period, divided by $\nu^2\omega^2A$ to make it dimensionless, is $7.9\times10^{-20}$ and $1.2\times10^{-10}$, respectively. Here the constants of Eq.~\eqref{eq:main} are evaluated as in the HBM prescription of Ref.~\cite{ACM2020}. A small residual therefore does not establish physical admissibility. The accuracy of the remaining response is investigated through an independent analytical approximation to Eq.~\eqref{eq:compact}.

\subsection{Estimation of the HBM error from the Bloch-vector length}
\label{sub:error}

To obtain the weak-coupling solution for the initial conditions~\eqref{eq:init}, we substitute the energy~\eqref{eq:Eg} into Eq.~\eqref{eq:compact}:
\begin{multline}
\left(\frac{d^2}{dt^2}+\nu^2\right)
\left(\frac{d^2}{dt^2}+\omega^2\right)x\\
+4k^2x\left(x\ddot x-\frac{\dot x^2}{2}
+\frac{\nu^2x^2}{2}+\frac{\nu^2A^2}{2}
-\frac{\hbar\omega}{2m}\right)=0.
\label{eq:weakstart}
\end{multline}
Using Eq.~\eqref{eq:init}, $p=m\dot x$ and the reconstruction relations~\eqref{eq:sxsy}, the four initial conditions are
\[
x(0)=A,\quad \dot x(0)=0,\quad
\ddot x(0)=-\nu^2A,\quad \dddot x(0)=0.
\]
At $k=0$, Eq.~\eqref{eq:weakstart} becomes
\[
x^{(4)}+(\nu^2+\omega^2)\ddot x+\nu^2\omega^2x=0,
\]
whose general solution for $\nu\ne\omega$ is
\[
x_0(t)=a\cos\nu t+b\sin\nu t+c\cos\omega t+d\sin\omega t.
\]
The initial conditions give $a=A$ and $b=c=d=0$. Thus $x_0(t)=A\cos\nu t$.

Since the coupling enters Eq.~\eqref{eq:weakstart} through $k^2$ and the initial conditions are independent of $k$, the corrections to $x_0$ and its derivatives are of order $k^2$ over a fixed time interval. Substitution of $x_0$ into the expression in parentheses multiplying $4k^2x$ in Eq.~\eqref{eq:weakstart} therefore neglects only terms of order $k^4$. The expression reduces to
\[
-\frac{\dot x_0^2+\nu^2x_0^2}{2}
+\frac{\nu^2A^2}{2}-\frac{\hbar\omega}{2m}
=-\frac{\hbar\omega}{2m}.
\]
Consequently, using $\hbar k^2/m=2\lambda^2\nu$, Eq.~\eqref{eq:weakstart} is approximated to second order in the coupling by the linear equation
\begin{equation}
\left(\frac{d^2}{dt^2}+\nu^2\right)
\left(\frac{d^2}{dt^2}+\omega^2\right)x
=4\lambda^2\nu\omega x.
\label{eq:lin}
\end{equation}
Its characteristic equation is
\begin{equation}
(\nu^2-\Omega^2)(\omega^2-\Omega^2)=4\lambda^2\nu\omega.
\label{eq:modes}
\end{equation}
For $\nu>\omega$ and sufficiently weak coupling, the two positive frequencies obtained from Eq.~\eqref{eq:modes} are determined by
\[
\Omega_{f,a}^2=\frac{\nu^2+\omega^2\pm
\sqrt{D^2+16\lambda^2\nu\omega}}{2},
\]
where $D=\nu^2-\omega^2$, and the upper and lower signs correspond to $\Omega_f$ and $\Omega_a$, respectively. In the limit $\lambda\to0$, these frequencies approach $\nu$ and $\omega$. The general solution of Eq.~\eqref{eq:lin} consists of sine and cosine terms at these two frequencies. The vanishing initial velocity and third derivative eliminate the sine terms. Imposing the remaining two initial conditions gives
\begin{equation}
x(t)=a_f\cos\Omega_ft+a_a\cos\Omega_at+O(\lambda^4),
\label{eq:twomode}
\end{equation}
where $a_f+a_a=A$ and $\Omega_f^2a_f+\Omega_a^2a_a=\nu^2A$. Equation~\eqref{eq:modes} yields
\begin{equation}
\frac{a_a}{A}=\frac{\Omega_f^2-\nu^2}{\Omega_f^2-\Omega_a^2}
=\frac{4\lambda^2\nu\omega}{D^2}+O(\lambda^4).
\label{eq:aminus}
\end{equation}
Thus the atomic-like amplitude is small compared with $A$ when $4\lambda^2\nu\omega\ll D^2$, but is nonzero. Unlike Eq.~\eqref{eq:twomode}, the first-order HBM response contains only one frequency.

Expanding the field-like roots of Eqs.~\eqref{eq:char} and \eqref{eq:modes} independently gives
\[
\begin{aligned}
\Omega_{1,f}^2&=\nu^2+\frac{4\lambda^2\nu\omega}{D}
+O(\lambda^4),\\
\Omega_f^2&=\nu^2+\frac{4\lambda^2\nu\omega}{D}
+O(\lambda^4).
\end{aligned}
\]
The field-like HBM frequency therefore agrees with $\Omega_f$ through second order in $\lambda$. Since $a_f=A-a_a$, the leading error of this HBM response comes from assigning the omitted amplitude $a_a$ to the field-like mode instead of the atomic-like mode.

Defining the normalized trajectory error by
\begin{equation}
\delta_N=\frac{\max_{0\leq t\leq T}|x_N(t)-x(t)|}{A},
\label{eq:delta}
\end{equation}
Eq.~\eqref{eq:aminus} gives
\begin{equation}
\delta_1=\frac{4\lambda^2\nu\omega}{D^2}C_T+O(\lambda^4),
\label{eq:dlin}
\end{equation}
where $C_T=\max_{0\leq t\leq T}|\cos\nu t-\cos\omega t|$. In the numerical comparisons we use $T=12\pi/\nu$; for the frequencies in Ref.~\cite{ACM2020}, $C_T=2$.

An independent measure of the accuracy of the HBM response is provided by the deviation of its reconstructed Bloch-vector length from unity,
\begin{equation}
\Delta_S=\max_{0\leq t\leq T}|S(t)-1|.
\label{eq:DS}
\end{equation}
To evaluate it, the Bloch vector is reconstructed at the prescribed energy $E_g$, not at an energy inferred from the approximate response. For $x_1=A\cos\theta$, where $\theta=\Omega_{1,f}t$ and $q=\Omega_{1,f}^2-\nu^2$, Eqs.~\eqref{eq:sxsy} and \eqref{eq:sz} give
\[
\begin{aligned}
\sigma_x&=\frac{\alpha q}{\lambda\nu}\cos\theta,\\
\sigma_y&=\frac{\alpha\Omega_{1,f}q}{\lambda\nu\omega}\sin\theta,\\
\sigma_z&=-1-\frac{2\alpha^2q}{\nu\omega}(1+\cos^2\theta).
\end{aligned}
\]
With $q=4\lambda^2\nu\omega/D+O(\lambda^4)$, the time-dependent terms in $S^2$ cancel at order $\lambda^2$. For the frequency ordering $\nu>\omega$ considered in Ref.~\cite{ACM2020}, this gives
\begin{equation}
\Delta_S=\frac{8\lambda^2\alpha^2(2\nu^2-\omega^2)}{D^2}
+O(\lambda^4).
\label{eq:Slin}
\end{equation}
Eliminating $\lambda^2$ between Eqs.~\eqref{eq:dlin} and \eqref{eq:Slin}, we obtain
\begin{equation}
\delta_1=\frac{\nu\omega C_T}{2\alpha^2(2\nu^2-\omega^2)}
\Delta_S+O(\lambda^4).
\label{eq:ratio}
\end{equation}
The Bloch-vector length thus provides an estimate of the leading trajectory error of the field-like HBM response without numerical integration of the governing equations. Table~\ref{tab:branch} compares the two responses for the parameters of Ref.~\cite{ACM2020}. The field-like response has a small but nonzero trajectory error, whereas the atomic-like response is excluded by Eq.~\eqref{eq:sxmax}.

\begin{table}[!t]
\centering
\caption{The two first-order HBM roots for the parameters of Ref.~\cite{ACM2020}. The dimensionless residual $\varepsilon_1$ is evaluated with the original HBM prescription; $\delta_1$ is defined in Eq.~\eqref{eq:delta}. The amplitude of $\sigma_x$ follows from Eq.~\eqref{eq:sxmax}.}
\label{tab:branch}
\small
\begin{tabular}{lcc}
\toprule
 & Field-like & Atomic-like\\
\midrule
$\Omega_1$ & $1.000000000163$ & $0.699999999682$\\
$\varepsilon_1$ & $7.9\times10^{-20}$ & $1.2\times10^{-10}$\\
Amplitude of $\sigma_x$ & $4.2\times10^{-5}$ & $6.6\times10^4$\\
$\delta_1$ & $1.3\times10^{-9}$ & $2.0$\\
\bottomrule
\end{tabular}
\end{table}

\section{Numerical investigation beyond weak coupling}
\label{sec:strong}

Equation~\eqref{eq:ratio} relates the trajectory error to the reconstructed Bloch-vector length at weak coupling. We now examine the validity of this relation as the coupling increases from the weak-coupling regime to values comparable with the characteristic coupling scale $\lambda_c$, and investigate whether increasing the harmonic order improves the trajectory accuracy.

\subsection{Numerical procedure}

To compare different HBM solutions of the same initial-value problem, we fix the energy in Eq.~\eqref{eq:compact} at $E_g$, as given by Eq.~\eqref{eq:Eg}. For the $N$th-order HBM approximation to Eq.~\eqref{eq:compact}, we use the trial function
\begin{equation}
x_N(t)=\sum_{j=0}^{N-1}a_j\cos[(2j+1)\Omega t],
\qquad \sum_{j=0}^{N-1}a_j=A.
\label{eq:ansatz}
\end{equation}
Substitution into Eq.~\eqref{eq:compact} and balancing the $N$ retained harmonics, together with the initial amplitude condition, gives $N+1$ equations for the $N$ amplitudes and the frequency $\Omega$.

For $N\ge2$ an alternative is to replace the last harmonic equation by
\begin{equation}
\Omega^2\sum_{j=0}^{N-1}(2j+1)^2 a_j=\nu^2 A .
\label{eq:acc}
\end{equation}
This constrained approximation satisfies all four initial conditions stated in Sec.~\ref{sub:error} and reconstructs the correct initial Bloch vector. In return, the coefficient of $\cos[(2N-1)\Omega t]$ in the residual is left free. For example, at $N=2$, Eq.~\eqref{eq:acc} fixes $a_1/A=(\nu^2/\Omega^2-1)/8$. This third harmonic corrects the acceleration while still oscillating at an integer multiple of $\Omega$.

For $N=1$, the characteristic equation becomes
\begin{multline}
(\nu^2-\Omega^2)(\omega^2-\Omega^2)-4\lambda^2\nu\omega\\
-\frac{7}{2}k^2A^2(\Omega^2-\nu^2)=0.
\label{eq:fixedEchar}
\end{multline}
Unlike Eq.~\eqref{eq:char}, this equation is obtained with the energy fixed independently of the HBM solution. Its field-like root has the same leading weak-coupling expansion as that of Eq.~\eqref{eq:char}.

We choose $\hbar=m=\nu=1$, $\omega=0.7$ and $\alpha=1$, and vary $\lambda$. The dimensionless coupling is expressed as $\lambda/\lambda_c$, where $\lambda_c=\sqrt{\nu\omega}/2$ coincides with the critical coupling of the quantum Rabi model in the limit $\omega/\nu\to\infty$ \cite{Hwang2015}; here it is used only as a coupling scale. At each coupling the two positive roots of Eq.~\eqref{eq:fixedEchar} are calculated. The Bloch vector is reconstructed for each candidate using Eqs.~\eqref{eq:sxsy} and \eqref{eq:sz} at energy $E_g$, and its deviation from unit length is evaluated using Eq.~\eqref{eq:DS}. The root with the smaller deviation is used as the starting solution for the second- and third-order HBM calculations. This selection does not ensure trajectory accuracy.

In addition to the trajectory error~\eqref{eq:delta} and Bloch-length deviation~\eqref{eq:DS}, we calculate the dimensionless residual
\begin{equation}
\varepsilon_N=\frac{\max_t|R_{E_g}[x_N](t)|}{\nu^2\omega^2 A},
\label{eq:eps}
\end{equation}
where $R_{E_g}[x_N]$ denotes the left-hand side of Eq.~\eqref{eq:compact} evaluated for $x_N$ at the prescribed energy $E_g$. The denominator is the amplitude of the linear term $\nu^2\omega^2x$ in the fourth-order equation evaluated at $x=A$; it has the same dimensions as the residual and provides a natural reference scale.

The reference trajectory is obtained by numerical integration of Eqs.~\eqref{eq:heis-a}--\eqref{eq:heis-e} with the initial conditions~\eqref{eq:init}, using the eighth-order Runge--Kutta method DOP853 \cite{Hairer1993} with relative and absolute tolerances $2.3\times10^{-14}$ and $2\times10^{-15}$, respectively. The trajectory error is sampled at 16001 points over $0\leq t\leq12\pi/\nu$. In the HBM calculations, the residual is projected onto the retained harmonics using 4096 uniform phase points. The residual and Bloch-length deviation are sampled at 8193 points over one period of each candidate. For Table~\ref{tab:branch}, the parameters of Ref.~\cite{ACM2020} were evaluated separately in 70-digit arithmetic with its original ansatz-dependent constants.

\begin{figure}[!t]
\centering
\includegraphics[width=\columnwidth]{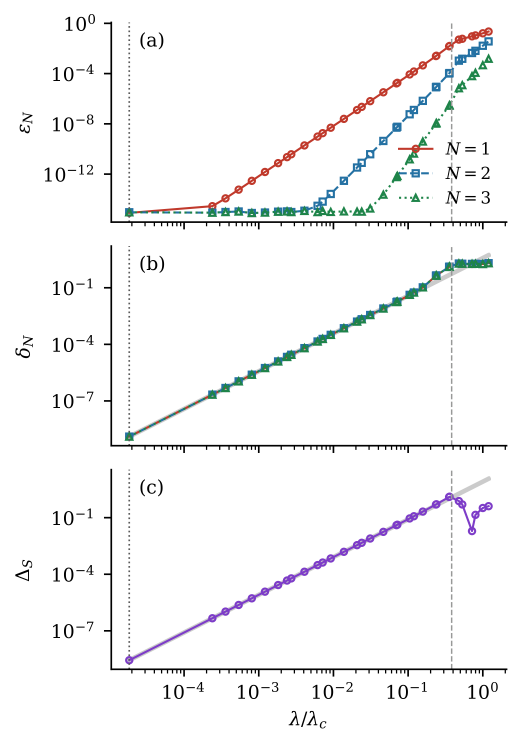}
\caption{Dependence of the HBM accuracy on the coupling $\lambda/\lambda_c$ at fixed energy $E_g$ (parameters in Table~\ref{tab:scan}). (a) Dimensionless residual $\varepsilon_N$ for first-, second-, and third-order harmonic balance solutions. (b) Corresponding trajectory errors $\delta_N$; the grey line represents Eq.~\eqref{eq:dlin}. (c) Deviation of the reconstructed Bloch-vector length from unity for the third-order solution; the grey line represents Eq.~\eqref{eq:Slin}. The dotted line indicates the coupling in Ref.~\cite{ACM2020}; the dashed line marks the root-selection switch at $\lambda/\lambda_c=0.383$.}

\label{fig:breakdown}
\end{figure}
\begin{table*}[!t]
\centering
\caption{Harmonic balance for Eq.~\eqref{eq:compact} in units
$\hbar=m=\nu=1$, with $\omega=0.7$ and $\alpha=1$. $\Omega_{1}$ is the root
selected by $\Delta_{S}$; $\varepsilon_{N}$ and $\delta_{N}$ are the
dimensionless residual \eqref{eq:eps} and the trajectory error \eqref{eq:delta} at order $N$;
$\Delta_{S}$, Eq.~\eqref{eq:DS}, refers to $x_{3}$. Residuals near
$10^{-15}$ are at the round-off level of double precision.}
\label{tab:scan}
\small
\begin{tabular}{llcccccc}
\toprule
$\lambda/\nu$ & $\lambda/\lambda_{c}$ & $\Omega_{1}$ & $\varepsilon_{1}$ &
$\varepsilon_{3}$ & $\delta_{1}$ & $\delta_{3}$ & $\Delta_{S}$\\
\midrule
$7.7136{\times}10^{-6}$ & $1.84{\times}10^{-5}$ & $1.000000000$
  & $8{\times}10^{-16}$ & $9{\times}10^{-16}$
  & $1.28{\times}10^{-9}$ & $1.28{\times}10^{-9}$ & $2.76{\times}10^{-9}$\\
$1{\times}10^{-3}$ & $2.39{\times}10^{-3}$ & $1.000002745$
  & $2.2{\times}10^{-11}$ & $1.1{\times}10^{-15}$
  & $2.15{\times}10^{-5}$ & $2.15{\times}10^{-5}$ & $4.64{\times}10^{-5}$\\
$3{\times}10^{-3}$ & $7.17{\times}10^{-3}$ & $1.000024709$
  & $1.8{\times}10^{-9}$ & $1.2{\times}10^{-15}$
  & $1.94{\times}10^{-4}$ & $1.94{\times}10^{-4}$ & $4.18{\times}10^{-4}$\\
$1{\times}10^{-2}$ & $2.39{\times}10^{-2}$ & $1.000274930$
  & $2.2{\times}10^{-7}$ & $1.0{\times}10^{-15}$
  & $2.14{\times}10^{-3}$ & $2.14{\times}10^{-3}$ & $4.65{\times}10^{-3}$\\
$3{\times}10^{-2}$ & $7.17{\times}10^{-2}$ & $1.002504746$
  & $1.8{\times}10^{-5}$ & $7.1{\times}10^{-13}$
  & $1.84{\times}10^{-2}$ & $1.84{\times}10^{-2}$ & $4.22{\times}10^{-2}$\\
$5{\times}10^{-2}$ & $0.120$ & $1.007127587$
  & $1.5{\times}10^{-4}$ & $4.3{\times}10^{-11}$
  & $5.6{\times}10^{-2}$ & $5.6{\times}10^{-2}$ & $0.119$\\
$0.10$ & $0.239$ & $1.031721568$
  & $2.6{\times}10^{-3}$ & $1.2{\times}10^{-8}$
  & $0.453$ & $0.454$ & $0.514$\\
$0.15$ & $0.359$ & $1.082483185$
  & $1.6{\times}10^{-2}$ & $3.1{\times}10^{-7}$
  & $1.32$ & $1.32$ & $1.30$\\
$0.20$ & $0.478$ & $0.830303268$
  & $5.1{\times}10^{-2}$ & $6.8{\times}10^{-6}$
  & $1.93$ & $1.93$ & $0.761$\\
$0.30$ & $0.717$ & $0.865102331$
  & $9.2{\times}10^{-2}$ & $6.3{\times}10^{-5}$
  & $1.83$ & $1.84$ & $1.95{\times}10^{-2}$\\
$\lambda_c/\nu$ & $1.00$ & $0.879657704$
  & $0.16$ & $4.7{\times}10^{-4}$
  & $1.80$ & $1.81$ & $0.326$\\
$0.50$ & $1.20$ & $0.884199374$
  & $0.22$ & $1.5{\times}10^{-3}$
  & $2.02$ & $2.01$ & $0.407$\\
\bottomrule
\end{tabular}
\end{table*}
\subsection{Numerical results and limitations}

The numerical results for the first three harmonic orders are presented in Table~\ref{tab:scan} and Fig.~\ref{fig:breakdown}.

Increasing the harmonic order substantially reduces the residual but produces little improvement in the trajectory accuracy. For example, at $\lambda/\lambda_c=0.24$, the residual decreases from $2.6\times10^{-3}$ to $1.2\times10^{-8}$ when the harmonic order is increased from one to three, whereas the trajectory error remains approximately $0.45$.

This behaviour is consistent with the weak-coupling solution~\eqref{eq:twomode}: increasing the harmonic order introduces higher odd harmonics of the field-like frequency but does not recover the independent atomic-like frequency. At order $\lambda^2$ the nonlinear contribution in Eq.~\eqref{eq:weakstart}, evaluated on $A\cos\nu t$, contains only the fundamental harmonic. For the frequency ordering considered here ($\nu>\omega$), the higher odd harmonics therefore enter at order $\lambda^4$, leaving the leading errors~\eqref{eq:dlin} and \eqref{eq:Slin} unchanged at each fixed harmonic order.

For $\lambda/\lambda_c\lesssim0.1$, the numerical results follow Eqs.~\eqref{eq:dlin} and \eqref{eq:Slin}. Even at $\lambda/\lambda_c=0.12$, these equations predict a trajectory error of $0.054$ and a Bloch-length deviation of $0.116$, in good agreement with the numerical values of $0.056$ and $0.119$, respectively.

Equation~\eqref{eq:dlin} also provides an estimate of the coupling below which a prescribed accuracy can be expected. For a normalized trajectory error of $10^{-2}$, this estimate gives $\lambda/\lambda_c\simeq0.052$ for the parameters considered here. This is a leading-order estimate at fixed initial amplitude, not a uniform error bound.

At larger couplings, the relation between the trajectory error and the Bloch-length deviation no longer holds. Near $\lambda/\lambda_c=0.383$, the frequency root with the smaller deviation changes. For example, at $\lambda/\lambda_c=0.72$, the third-order HBM solution yields a Bloch-length deviation of approximately $0.02$, while its trajectory error is $1.84$. Thus the Bloch-length criterion remains useful for excluding physically unacceptable responses, but a small deviation from unit length does not, in general, guarantee trajectory accuracy.


\subsection{Effect of imposing the initial acceleration}

Increasing the harmonic order substantially reduces the equation residual without necessarily reducing the position error, as seen in the preceding subsection. Moreover, the standard HBM response does not necessarily satisfy the initial acceleration condition. We now examine whether imposing this condition improves the accuracy of the approximate solution.

For the $N$th-order HBM response ($N\ge2$), we replace the last harmonic balance condition by the initial acceleration condition~\eqref{eq:acc}. We denote the resulting response by $x_N^{\rm c}$. We first examine the effect of this replacement at weak coupling on the field-like branch, and then compare the two prescriptions numerically.

Let $h=2N-1$ and $Q=4\lambda^2\nu\omega/D$, with $D=\nu^2-\omega^2>0$. As shown in Sec.~\ref{sub:error}, the nonlinear term of Eq.~\eqref{eq:weakstart}, evaluated at $x_0=A\cos\nu t$, contains only the fundamental harmonic at order $\lambda^2$. Both prescriptions therefore give $\Omega^2=\nu^2+Q+O(\lambda^4)$. For the higher harmonics that remain balanced, the linear coefficient $(1-n^2)\nu^2(\omega^2-n^2\nu^2)$ is nonzero for odd $n\ge3$. Their amplitudes are consequently of order $\lambda^4$ or smaller.

Subtracting $\Omega^2\sum_j a_j=\Omega^2 A$ from Eq.~\eqref{eq:acc} determines the amplitude of the last harmonic:
\begin{equation}
\frac{a_{N-1}}{A}=-\frac{Q}{(h^2-1)\nu^2}+O(\lambda^4).
\label{eq:last}
\end{equation}
Unlike the standard HBM response, the highest harmonic now has an amplitude of order $\lambda^2$. Its contribution to the residual is obtained by multiplying this amplitude by the corresponding linear coefficient. With the normalization in Eq.~\eqref{eq:eps}, this gives
\begin{equation}
\varepsilon_N^{\rm c}=
\frac{Q(h^2\nu^2-\omega^2)}{\nu^2\omega^2}+O(\lambda^4).
\label{eq:icres}
\end{equation}
Thus, at fixed harmonic order, imposing the initial acceleration introduces a residual at order $\lambda^2$, with a leading coefficient that increases quadratically with $h$.

We next examine the position error. Since the initial position remains $A$, the change in the amplitude of the last harmonic is accompanied by an equal and opposite change in the fundamental amplitude. Subtracting the weak-coupling solution~\eqref{eq:twomode} from $x_N^{\rm c}$ gives
\begin{equation}
\frac{x_N^{\rm c}-x}{A}
=\frac{Q}{D}\bigl[G_h(\nu t)-\cos\omega t\bigr]+O(\lambda^4),
\label{eq:Gerror}
\end{equation}
where $G_h(z)=(1+\eta)\cos z-\eta\cos(hz)$ and $\eta=D/[(h^2-1)\nu^2]$. Using $1-\cos(hz)\le h^2(1-\cos z)$ gives $1-G_h(z)\ge (\omega^2/\nu^2)(1-\cos z)\ge0$. Since $h$ is odd, $G_h(z+\pi)=-G_h(z)$, and hence $|G_h(z)|\le1$.

If the two uncoupled oscillations attain opposite extrema simultaneously within the interval $[0,T]$ (i.e., $C_T=2$), then at that instant $G_h(\nu t)=\cos\nu t=\pm1$ and $\cos\omega t=\mp1$. The maximum absolute value of the bracket in Eq.~\eqref{eq:Gerror} is therefore exactly two, giving
\begin{equation}
\delta_N^{\rm c}=\frac{8\lambda^2\nu\omega}{D^2}+O(\lambda^4).
\label{eq:icerr}
\end{equation}
This is the same leading maximum position error as for standard HBM in Eq.~\eqref{eq:dlin}, even though the time dependence of the error changes. For $\omega/\nu=0.7$ and $T=12\pi/\nu$, the opposite extrema occur at $\nu t=10\pi$. All of these weak-coupling expansions are taken at fixed $N$ and on a fixed time interval.

To test these results numerically, the standard and constrained responses were calculated separately from the original scan, using 55 decimal digits of working precision for the Fourier products and harmonic equations. The standard responses were obtained using the selected first-order root as in Sec.~5.1. The constrained branches were continued from the corresponding uncoupled frequencies, and each comparison used the constrained response on the branch selected for the standard response. The position error was sampled at 32\,001 time points and the residual and Bloch-length deviation at 16\,385 phase points per period.

At $\lambda/\nu=0.01$, both third-order responses give a position error of $2.14\times10^{-3}$ to three significant figures, whereas the two-frequency solution~\eqref{eq:twomode} gives $4.00\times10^{-5}$ on the same interval. Equation~\eqref{eq:icres} predicts constrained residuals of $0.00954$ and $0.0275$ for $N=2$ and $3$, respectively, compared with $0.00955$ and $0.0275$ numerically. Additional tests for $N=2,3,4,5,7$ over $5\times10^{-5}\le\lambda/\nu\le10^{-3}$ confirm the fourth-order scaling of the remainder in Eq.~\eqref{eq:Gerror}.

At stronger coupling ($\lambda/\nu=0.30$), the reconstructed initial Bloch vector of the standard third-order response is approximately $(-0.859,0,0.473)$, with length $0.981$. Although the atom was prescribed to be initially in its ground state, the reconstructed vector gives an excited-state population $(1+\sigma_z(0))/2\simeq0.736$. The length remains between $0.98052$ and $0.98057$ throughout the evolution, yet the normalized position error is $1.84$.

Imposing Eq.~\eqref{eq:acc} restores the prescribed initial vector exactly. According to Eq.~\eqref{eq:integral}, the subsequent deviation from unit length then arises entirely from the weighted residual. At the same coupling, the constrained third-order response reaches a Bloch-vector length of $5.69$, while its position error is $1.81$.

In all 24 comparisons ($N=2,3$ at twelve couplings), the constrained response exceeds unit length at some time and has a larger residual $\varepsilon_N$ and Bloch-length deviation $\Delta_S$ than the corresponding standard response. The position error may increase or decrease. Thus, for the particular replacement~\eqref{eq:acc} and the branches examined, satisfaction of all initial conditions does not necessarily improve the position response.

\section{Conclusions}
\label{sec:conclusions}

The three initial-condition-dependent constants of the fourth-order nonlinear differential equation for the quantum Rabi model combine into a single parameter proportional to the conserved energy under the mean-field approximation. At fixed energy, the three components of the Bloch vector are reconstructed from the position expectation value and its first three time derivatives. The resulting Bloch-length criterion provides a physical admissibility test for solutions of the reduced equation, and the bound involving its two transverse components also holds for exact quantum expectation values.

An exact relation between the squared Bloch-vector length and the equation residual separates the initial deviation from unity from its subsequent variation during evolution. For an initially pure atomic state within the closed equations, unit length is necessary but does not ensure either the prescribed initial atomic state or satisfaction of the differential equation. The initial direction of the Bloch vector must therefore also be checked.

At weak coupling and away from resonance, the criterion excludes the atomic-like root of the single-frequency HBM approximation investigated in our previous work. On the field-like branch, omission of the independent atomic-like oscillation produces the leading position error, which can be estimated from the reconstructed Bloch-vector length in this regime. Increasing the harmonic order can greatly reduce the residual without improving position accuracy. Replacing the last harmonic balance condition by the initial acceleration restores the prescribed initial vector, yet leaves the leading maximum position error unchanged on intervals where the uncoupled oscillations reach opposite extrema simultaneously. In the numerical comparisons, this constraint increased both the residual and the Bloch-length deviation without systematically improving position accuracy. The results at stronger coupling further show that a small residual or a near-unit Bloch-vector length alone cannot establish trajectory accuracy. The initial conditions, residual, and reconstructed atomic state must be assessed together.

\section*{Funding}
This research did not receive any specific grant from funding agencies in
the public, commercial, or not-for-profit sectors.

\section*{Data availability}
Numerical reproduction code and generated data accompany the submission.

\section*{Declaration of generative AI and AI-assisted technologies in the manuscript preparation process}
During preparation of this work, ChatGPT (OpenAI) was used to assist with
mathematical and numerical checks, reproduction code and manuscript editing.
The authors take responsibility for the final content of the article.


\end{document}